\documentclass[journal]{IEEEtran}
\usepackage[utf8]{inputenc}
\usepackage[T1]{fontenc}
\usepackage{amsmath,amsfonts}
\usepackage{array}
\usepackage{booktabs}
\usepackage{graphicx}
\usepackage{cite}
\usepackage{url}
\usepackage{tikz}
\usetikzlibrary{positioning,arrows.meta,fit}
\begin{document}

\title{A Protocol-Based XAI Framework for 5G Intrusion Detection}

\author{Laura~Batista, Pedro~Marques, Filipe~Pinto, Cristina~Wanzeller, and~Sim\~{a}o~Paredes%
\thanks{L. Batista, P. Marques, and F. Pinto are with Altice Labs, 3810-106 Aveiro, Portugal (e-mail: \protect\url{laura-m-batista@alticelabs.com}; \protect\url{pedro-marques-martinez@alticelabs.com}; \protect\url{filipe-c-pinto@alticelabs.com}).}%
\thanks{L. Batista and S. Paredes are with the Coimbra Institute of Engineering (ISEC), Polytechnic University of Coimbra, 3030-199 Coimbra, Portugal (e-mail: \protect\url{sparedes@isec.pt}). S. Paredes is also with the Centre for Informatics and Systems of the University of Coimbra (CISUC/LASI), 3030-290 Coimbra, Portugal.}%
\thanks{P. Marques and C. Wanzeller are with the School of Technology and Management of Viseu (ESTGV), Polytechnic University of Viseu, 3504-510 Viseu, Portugal (e-mail: \protect\url{cwanzeller@estgv.ipv.pt}).}%
\thanks{L. Batista and P. Marques contributed equally to this work.}}

\markboth{IEEE Networking Letters}{Batista \MakeLowercase{\textit{et al.}}: A Protocol-Based XAI Framework for 5G Intrusion Detection}

\maketitle

\begin{abstract}
Machine learning intrusion detection in 5G networks needs explanations that analysts can trust. This work proposes an XAI framework based on interventional TreeSHAP in which each flow is explained against a background set of the same protocol, so that values of different protocols are never mixed. The framework is applied to the 5G-NIDD dataset under binary, multiclass and one-vs-rest formulations, and evaluated for descriptive accuracy, sparsity and stability. Decisions are explained by behavioural features, such as connection counts, destination ports and traffic volumes, rather than the protocol, and removing the top-ranked features degrades detection more than removing random ones.
\end{abstract}


\section{Introduction}
\IEEEPARstart{M}{achine} Learning (ML) intrusion detection systems (IDS) proposed for 5G networks often reach high detection rates on public datasets~\cite{sadhwani2025,kale2024}. In operation, each decision reaches a security analyst, who needs to understand which characteristics of the traffic led to it in order to trust it and decide on a response~\cite{neupane2022,moustafa2023}.

Explainable Artificial Intelligence (XAI) provides methods that make the decisions of ML models understandable to humans~\cite{arrieta2020}. \emph{Local} explanations justify a single prediction, which in an IDS corresponds to one decision. \emph{Global} explanations describe the behaviour of the model over many inputs, and show what it has learned about each attack~\cite{arrieta2020}.

SHapley Additive exPlanations (SHAP)~\cite{lundberg2017} is among the most used XAI methods in IDS research~\cite{neupane2022,arreche2024}. Based on Shapley values from cooperative game theory, it assigns each feature a contribution to a prediction, and the contributions of all features add up to the difference between that prediction and a reference value. For tree ensembles, TreeSHAP computes these values exactly~\cite{lundberg2020}, and averaging their magnitude over many flows turns local explanations into a global one.

To compute a contribution, SHAP replaces the value of a feature with values taken from a set of reference flows, the background set, and this can be done in two ways~\cite{chen2020,covert2021}. The observational mode keeps the dependences between features and describes what is informative in the data, so it may credit features the model does not use. The interventional mode replaces each value independently and describes what the model itself uses, which is what an analyst needs to judge a decision. This independence has a cost in network traffic, where many features only exist for some protocols: handshake times, for instance, are only defined for TCP. With a background set that mixes protocols, the interventional mode builds flows that cannot occur, such as a UDP flow with TCP handshake times, and part of the explanation goes to the protocol instead of the behaviour of the flow.

The explanation of a detector also depends on how the detection problem is formulated. The same traffic can be modelled, for example, as benign-versus-malicious detection or as attack categorization. Each formulation asks the model a different question and may lead to a different explanation of the same decision. XAI studies on 5G intrusion detection explain and evaluate a single formulation~\cite{lau2025,toluwaleke2025,uccello2025}, and the effect of the formulation on the content and quality of the explanations has not been examined. This work makes three contributions:
\begin{enumerate}
\item an XAI framework based on interventional TreeSHAP with a background set per protocol, which explains each flow only against flows of the same protocol;
\item the identification of the features that support the decisions of three common problem formulations, for each decision and for each attack, trained under identical conditions on traffic from a real 5G network;
\item an evaluation of the quality of these explanations in terms of descriptive accuracy, sparsity and stability.
\end{enumerate}

\section{Methodology}

\subsection{Dataset and Preprocessing}
The 5G-NIDD dataset~\cite{siriwardhana2025} was captured on a real non-standalone 5G network with two base stations, each serving benign user equipment and one attacker. All attacks target a server in the multi-access edge computing environment. Five are denial-of-service attacks: UDP, ICMP, SYN and HTTP floods and Slowrate DoS. The other three are port scans: SYN, TCP Connect and UDP.

The packets were converted into flows with Argus. Empty, constant, redundant and identifier features were removed, together with features that reflect the configuration of the testbed rather than the behaviour of the traffic: time-to-live, TCP options and window size, type-of-service marks, Argus flags and mean packet size~\cite{kale2024}; trained with them, the models would assign them 42--46\% of the SHAP explanation without improving F1 (change of at most 0.001). Two groups of features were constructed. Argus splits long communications into several flow records, so the duration, packets and bytes of each record were replaced by cumulative values over the communication (cDur, cSrcPkts, cDstPkts, cSrcBytes, cDstBytes). Floods and scans are only visible across many flows, so counts over the previous 60~s were added: new connections and distinct destination ports from the same source to the same destination (nConns, nDports). Absent values were set to $-1$. After removing duplicates, 783\,757 flows and 30 features remain; categorical features are one-hot encoded. The flows are split into training (80\%) and test (20\%) sets with stratified group $k$-fold, grouped by communication.

\subsection{Problem Formulations}
Three formulations are trained with the same flows, split, features, algorithm and hyperparameters:
\begin{itemize}
\item \textbf{Binary:} a single model separating benign from malicious traffic. Its explanation shows what makes traffic malicious.
\item \textbf{Multiclass:} a single model for benign traffic and the eight attacks. Its explanation shows what distinguishes each attack from the other classes.
\item \textbf{One-vs-rest:} one binary model per attack, with all other traffic as the negative class. Its explanation shows what characterises each attack.
\end{itemize}

\subsection{Model Selection}
Decision tree (DT), random forest (RF), XGBoost, multilayer perceptron (MLP) and logistic regression (LR), with balanced class weights, were trained for each formulation (Table~\ref{tab:selection}). The metric is the macro-F1 for the binary and multiclass formulations and the mean attack-class F1 for one-vs-rest. RF (100 trees, maximum depth 20) has the best mean rank and is used in the rest of the study.

\begin{table}[!t]
\caption{F1 and inference time of the candidate models in each formulation (one-vs-rest: mean F1 and total time of the eight models).}
\label{tab:selection}
\centering
\setlength{\tabcolsep}{3.5pt}
\begin{tabular}{lcccccc}
\toprule
 & \multicolumn{3}{c}{F1} & \multicolumn{3}{c}{Inference ($\mu$s/flow)}\\
\cmidrule(lr){2-4}\cmidrule(lr){5-7}
Model & Bin. & Multi. & OvR & Bin. & Multi. & OvR\\
\midrule
RF      & 0.873 & 0.965 & 0.987 & 1.76 & 2.28 & 6.59 \\
XGBoost & 0.840 & 0.955 & 0.986 & 2.58 & 15.16 & 12.78\\
MLP     & 0.842 & 0.955 & 0.986 & 0.51 & 0.54 & 6.11\\
DT      & 0.803 & 0.947 & 0.981 & 0.10 & 0.11 & 0.41\\
LR      & 0.803 & 0.944 & 0.962 & 0.26 & 0.33 & 2.06\\
\bottomrule
\end{tabular}
\end{table}

\subsection{XAI Framework}
\begin{figure}[!t]
\centering
\includegraphics[width=\columnwidth]{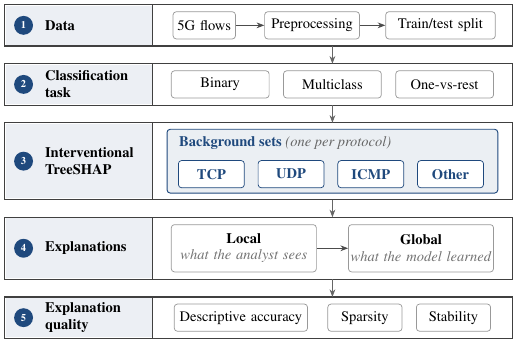}
\caption{XAI framework.}
\label{fig:framework}
\end{figure}

Each model is explained with interventional TreeSHAP~\cite{lundberg2020}, first for each flow (local level) and then for each attack (global level), as shown in Fig.~\ref{fig:framework}. The SHAP values of a flow add up to the difference between its predicted probability and the mean prediction over the background set, and only features that the model actually uses receive credit.

This work does not use a single background set for all flows. Such a set mixes protocols, so a flow would be compared with values that cannot occur for it, and part of its explanation would reflect its protocol rather than its behaviour. Instead, there is one background set per protocol (TCP, UDP, ICMP and other), with 20 training flows of each class present in it, and each flow is explained against its own set. Its SHAP values thus measure how the flow deviates from typical traffic of the same protocol, which therefore receives no credit.

The explained flows are a test sample common to all formulations, with 300 flows per attack (all 183 test flows of ICMPFlood) and 300 benign flows per protocol, 3\,483 in total.

At the \emph{local} level, each flow is explained from the output that corresponds to its decision: the malicious output of the binary model, the output of the flow's class in the multiclass model and the attack output of the one-vs-rest model of that attack. This is the explanation an analyst sees for one decision. Formulations are compared by the number of features shared by the five most important features of the same flow.

At the \emph{global} level, the local explanations of the flows of each attack are aggregated. The SHAP values of one-hot encoded columns are first summed back to the original feature; the importance of a feature is then its mean absolute SHAP value over those flows, divided by the sum over all features, and expresses its share of the explanation. This level describes what each model has learned about each attack; formulations are compared by the features shared by their five most important features, and the quality metrics of Section~\ref{sec:quality} are computed on it.

\subsection{Explanation Quality}\label{sec:quality}
The quality of the explanations is evaluated with three metrics used in the evaluation of XAI for intrusion detection~\cite{warnecke2020,arreche2024}:
\begin{itemize}
\item \textbf{Descriptive accuracy} assesses whether the most important features are those the model depends on. The model is retrained without the $k$ most important features ($k=1,3,5,10$) on a stratified sample of 200\,000 training flows, and its test F1 is compared with that obtained after removing $k$ random features (three repetitions).
\item \textbf{Sparsity} assesses how concise an explanation is. It is measured with the Gini index of the global importances of each attack~\cite{chalasani2020}, averaged over the attacks; it is 0 when all features are equally important and approaches 1 when a few features concentrate the explanation.
\item \textbf{Stability} assesses whether the explanation is consistent across training runs. Each model is trained with three seeds and, for each attack, the number of features common to the three top-5 lists is divided by five.
\end{itemize}

\section{Results}
\begin{figure}[!t]
\centering
\includegraphics[width=\columnwidth]{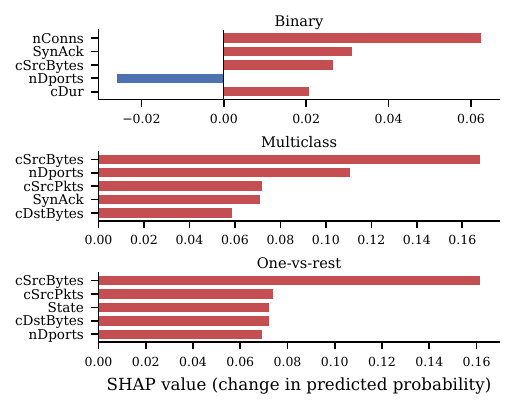}
\caption{Local explanations of a SYNFlood flow from the test set.}
\label{fig:local}
\end{figure}

Fig.~\ref{fig:local} shows the local explanations of one SYNFlood flow taken from the test set and detected by the three formulations; for each formulation, only the five features with the largest absolute SHAP value are shown. Each bar shows how much a feature changes the predicted probability of the decision for this flow: red bars push the prediction towards the decision and blue bars away from it, and the decision results from their sum. The binary model justifies the decision mainly with the new connections opened by the source, the SYN--ACK delay and the bytes sent. The number of distinct destination ports appears in blue because this flow contacted a single port, as 92\% of benign flows do, which lowers its probability of being malicious. The multiclass model justifies the decision with the bytes and packets sent and the number of destination ports; here, the single port supports SYNFlood against the SYN scans. Across all attack flows, the multiclass and one-vs-rest explanations share on average 4.3 of their five most important features, against 3.0 between the binary and multiclass models and 2.7 between the binary and one-vs-rest models.

\begin{figure}[!t]
\centering
\includegraphics[width=\columnwidth]{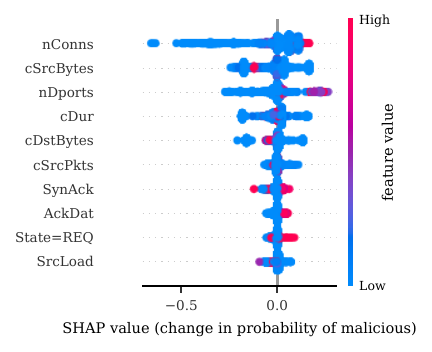}
\caption{Global explanation of the binary model.}
\label{fig:beeswarm}
\end{figure}

Fig.~\ref{fig:beeswarm} summarises the binary model over the 3\,483 explained flows, benign and malicious; only the ten features with the highest mean absolute SHAP value are shown, in that order. Each point is one flow, placed at the SHAP value of the feature and coloured by the value of that feature. Points to the right raise the probability of malicious relative to a typical flow of the same protocol.

A feature spreads in both directions when its high and low values are typical of different classes. For example, the number of new connections opened by the source pushes towards malicious when it is high, as in floods, and towards benign when it is low. The number of distinct destination ports behaves in the same way: many ports, as in scans, push towards malicious, while a single port pushes away from it, as for the SYNFlood flow of Fig.~\ref{fig:local}. Large volumes sent by the source push towards benign.

\begin{figure*}[!t]
\centering
\includegraphics[width=\textwidth]{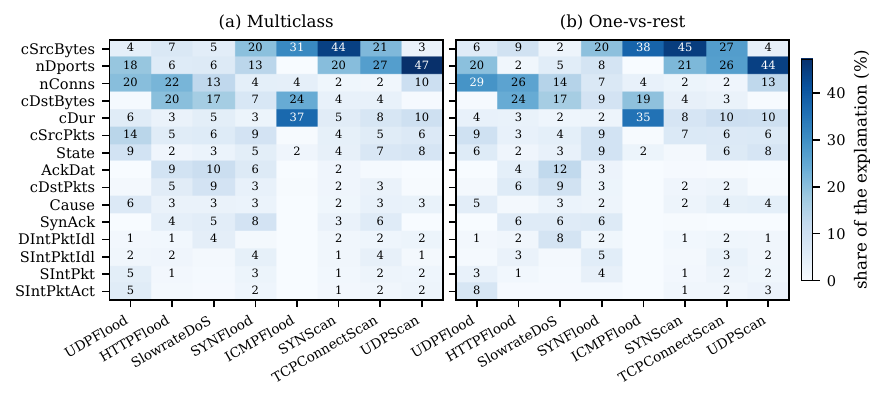}
\caption{Global explanations: share of the explanation (\%) per feature and attack.}
\label{fig:global}
\end{figure*}

Fig.~\ref{fig:global} compares the global explanations of the multiclass and one-vs-rest models. Both rely on the same main feature for six of the eight attacks and share on average 4.1 of their five most important features. For SYNFlood, the multiclass model gives the number of destination ports 13\% of the explanation, against 8\% in the one-vs-rest model, as a single port separates the flood from the SYN scans; the one-vs-rest model relies more on the connection state and the bytes returned, which separate the flood from all other traffic.

Descriptive accuracy confirms that the explanations point to the features the models depend on (Table~\ref{tab:quality}). In the three formulations, removing the most important features lowers F1 more than removing the same number of random features.

\begin{table}[!t]
\caption{Explanation quality per formulation.}
\label{tab:quality}
\centering
\setlength{\tabcolsep}{4pt}
\begin{tabular}{lccc}
\toprule
 & Binary & Multiclass & One-vs-rest\\
\midrule
\multicolumn{4}{l}{\emph{Descriptive accuracy (F1)}}\\
\quad All features & 0.843 & 0.957 & 0.986\\
\quad Without top-5 & 0.819 & 0.631 & 0.720\\
\quad Without 5 random & 0.843 & 0.955 & 0.973\\
\quad Without top-10 & 0.818 & 0.628 & 0.708\\
\quad Without 10 random & 0.830 & 0.955 & 0.931\\
\midrule
Sparsity & 0.73 & 0.73 & 0.75\\
Stability & 0.83 & 0.88 & 0.83\\
\bottomrule
\end{tabular}
\end{table}

Sparsity and stability complete the evaluation (Table~\ref{tab:quality}). In all formulations, the five most important features account for about 70\% of each attack's explanation, and sparsity depends more on the attack than on the formulation. The multiclass explanations are the most stable across training runs.

\section{Conclusion}
This work proposed an XAI framework for ML intrusion detection in 5G networks, based on interventional TreeSHAP with a background set per protocol, and applied it to three common formulations trained on the 5G-NIDD dataset. Comparing each flow only with flows of the same protocol keeps the explanations on the behaviour of the traffic. The binary model relies mainly on connection counts and traffic volumes, whereas the multiclass and one-vs-rest models mostly agree on the features that characterise each attack. In all formulations, the explanations point to the features the models depend on and concentrate on a few of them. Future work includes other 5G datasets and models.

\end{document}